\documentclass[aps,prd,reprint,amsmath,amssymb,superscriptaddress]{revtex4-2}
\usepackage{graphicx}
\usepackage{subfig}
\usepackage{epsfig}
\usepackage{dcolumn}
\usepackage{multirow}
\usepackage{rotating}
\usepackage{verbatim}
\usepackage{bm}
\usepackage{color}
\usepackage{soul}
\usepackage{orcidlink}
\usepackage[utf8]{inputenc}
\usepackage{physics}
\usepackage{hyperref}
\hypersetup{
colorlinks=true,
linkcolor=blue,
filecolor=magenta,
urlcolor=blue,
citecolor=blue,
pdftitle={Sharelatex Example},}

\def\beqa{\begin{eqnarray}}
\def\eeqa{\end{eqnarray}}

\begin{document}

\title{Gluon Wigner Distributions from Impact Parameter Dependent Dipole Amplitudes in Small-$x$ QCD}

\author{Gabriel S. Ramos \,\orcidlink{0000-0002-3579-3878}}
\email{gsramos.7@hotmail.com}
\affiliation{
High Energy Physics Phenomenology Group, GFPAE, Institute of Physics,
Federal University of Rio Grande do Sul ($\text{UFRGS}$),\\
Caixa Postal 15051, CEP 91501-970, Porto Alegre, RS, Brazil
}

\author{Magno V. T. Machado \,\orcidlink{0000-0003-2821-8266}}
\email{magnus@if.ufrgs.br}
\affiliation{
High Energy Physics Phenomenology Group, GFPAE, Institute of Physics,
Federal University of Rio Grande do Sul ($\text{UFRGS}$),\\
Caixa Postal 15051, CEP 91501-970, Porto Alegre, RS, Brazil
}

\author{Gabriel Rabelo-Soares \,\orcidlink{0000-0003-3843-4747}}
\email{gabriel.r.soares@dac.unicamp.br}
\affiliation{
Instituto de Física Gleb Wataghin,
Universidade Estadual de Campinas (UNICAMP),\\
Rua Sérgio Buarque de Holanda, 777,
CEP 13083-859, Campinas, SP, Brazil
}
\affiliation{Institute of Nuclear Physics, Polish Academy of Sciences (IFJ PAN), ul. Radzikowskiego 152, 31-342 Krakow, Poland}

\author{Reinaldo Francener \,\orcidlink{0000-0001-7176-388X}}
\email{reinaldofrancener@gmail.com}
\affiliation{Institute of Physics and Mathematics, Federal University of Pelotas (UFPel), \\ Postal Code 354,  96010-900, Pelotas, RS, Brazil.}

\author{Giorgio Torrieri \,\orcidlink{0000-0002-0611-766X}}
\email{torrieri@unicamp.br}
\affiliation{
Instituto de Física Gleb Wataghin,
Universidade Estadual de Campinas (UNICAMP),\\
Rua Sérgio Buarque de Holanda, 777,
CEP 13083-859, Campinas, SP, Brazil
}

\begin{abstract}
In quantum chromodynamics (QCD), the Wigner distribution provides a phase-space representation of hadron structure, offering a framework for multidimensional hadron tomography. In this work, we investigate the gluon Wigner distribution in the small-x regime, extracting it from impact-parameter-dependent dipole amplitudes. We consider analytical parametrizations as toy models, including the Golec-Biernat–W\"usthoff (GBW) like and impact-parameter-dependent McLerran–Venugopalan (IP-MV) models, as well as a dipole amplitude obtained by the K-matrix unitarization prescription. We also obtain the Wigner distribution from numerical solutions of the impact-parameter-dependent Balitsky–Kovchegov (bBK) equation. We compare the resulting distributions across different rapidities to examine their model dependence and evolution. Furthermore, we extend the analysis to nuclear Wigner distributions for light and heavy nuclei.
\end{abstract}
\maketitle
\section{Introduction}
\label{introduction}
Fundamental concepts of quantum mechanics, in particular quantum information, have recently been extensively explored in high-energy physics. In particular, quantum entanglement \cite{PhysRevD.95.114008, PhysRevD.104.L031503, hentschinski2022maximally}, decoherence \cite{Armesto:2019mna, Li:2020bys, Ramos:2022gia, Chachamis:2023omp,Ramos:2025tge}, Krylov complexity \cite{Ktylov:Kutak:24} and Wigner quasi-probability distributions \cite{Ji:2003ak, PhysRevD.69.074014,lorce2011quark, HAGIWARA2015158,Hatta:2016:Wigner:Dijet,PhysRevD.94.094036} have emerged as powerful theoretical tools for investigating the partonic structure of hadrons. One remarkable example is the deep inelastic scattering (DIS) that can serve as a probe of entanglement, in which only a subset of the hadronic degrees of freedom is probed by the photon ~\cite{PhysRevD.95.114008,PhysRevD.104.L031503}. Characterizing quantum entanglement between the probed and spectator sectors of the hadronic state allows defining an entanglement entropy that, in the high-energy limit, can be expressed in terms of the Shannon entropy of the corresponding partonic microstates. This perspective has stimulated a broad research program at the interface between quantum information theory and QCD, spanning theoretical developments and experimental investigations~\cite{hentschinski2022maximally,PhysRevLett.131.241901,PhysRevLett.124.062001,q8s9-kd9s,PhysRevD.101.074040,Afik:2025ejh,Datta:2024hpn,Altomonte:2024upf,Ktylov:Kutak:24,Hentschinski:2024gaa,Kutak:2025syp,Hentschinski:2026otq,ATLAS:2023fsd,Golec-Biernat:2025hwa,Afik:2026pxv}.

Wigner quasi-probability distributions constitute the main subject of the present work. This formalism was extended to QCD more than two decades ago through the introduction of six-dimensional (6D) distributions combining three-dimensional light-front momentum with three-dimensional instant-form position~\cite{Ji:2003ak,PhysRevD.69.074014}. The five-dimensional (5D) formulation employed in the present work, defined entirely within the light-front framework, was subsequently introduced as the transverse Fourier transform of the generalized transverse momentum dependent distributions (GTMDs)~\cite{lorce2011quark}. In the QCD framework the quark and gluon Wigner distributions are represented by $xW(x,k,b)$, with $x$ being the longitudinal momentum fraction, $k$ and $b$, respectively, the transverse coordinates of momentum and impact parameter of the partons. These distributions are of particular interest as they provide the most complete phase-space description of the partonic structure of the nucleon~\cite{PhysRevD.69.074014}.

Representing the most general single-parton phase-space distribution, the Wigner distribution naturally encompasses the information contained in several lower-dimensional distributions~\cite{Diehl2016}. In particular, its marginal distributions obtained by integration over either of the transverse variables, $b$ or $k$, yield the transverse momentum dependent distributions (TMDs) and the impact-parameter-space representation of the generalized parton distributions (GPDs) at zero skewness, respectively (for a recent review \cite{Guo:2026swz, Boussarie:2023izj} and references therein). Wigner distributions are also closely related to the GTMDs, originally introduced in Refs.~\cite{meissner2008generalized,meissner2009generalized}. These distributions are in principle accessible at the EIC~\cite{AbdulKhalek:2021gbh} and suitable for studying exclusive processes~\cite{Bhattacharya:2018lgm, Linek:2023kga, Boer:2023mip, Linek:2024dzs}.

Wigner distributions are very rich in information because they encode quantum correlations in phase space. At the same time, by the uncertainty principle, the momentum and position can not be probed by an arbitrary resolution; as a consequence, it will be very often treated as a quasi-probability distribution, as it may present negative regions in phase space. Although in the QCD scenario the transverse variables of momentum and impact parameter are not conjugate variables (for more detailed discussion see \cite{Burkardt:2015qoa}), they still do not commute, and the quantum correlations lead to the features of oscillations and negativity in the distribution.

In this matter, Husimi distributions are very often used in the literature. These distributions are obtained through a Gaussian smearing of the Wigner distribution over the minimum-uncertainty phase-space cell~\cite{HAGIWARA2015158}. Intuitively, the Gaussian smearing works as a zoom-out of the phase space in such a way that all the quantum correlations are now at a scale not accessible by the system, with the new cell size of the phase space $\sigma_\mathtt{x} \sigma_\mathtt{p} \ge 1/2$. These developments were later extended to the study of the Wehrl entropy~\cite{wehrl1979relation} in quantum mechanics, establishing a direct connection between nucleon tomography, quantum information, and statistical aspects of the partonic structure~\cite{PhysRevD.97.094029}. More recently, an important breakthrough was achieved in the small-$x$ regime by demonstrating that the gluon Wigner distribution can be directly related to the impact-parameter dependent dipole scattering amplitude, thereby providing both a realistic phenomenological framework for its calculation and a possible experimental access through diffractive dijet production in DIS~\cite{Hatta:2016:Wigner:Dijet, Hagiwara:2017fye}. This relation was subsequently exploited to compute the Wigner, Husimi, and GTMD distributions by solving the impact-parameter-dependent BK equation, incorporating the effects of gluon saturation in the Colour Glass Condensate (CGC) framework~\cite{PhysRevD.94.094036}.

In our recent work~\cite{zqgw-wt6x}, we investigated the connection between the Wehrl entropy and the partonic entanglement entropy, valid in the small-x region, within a gluon spectator model. It was shown that the Wehrl entropy obtained from the normalized Husimi distribution can be decomposed into a partonic entanglement entropy term and a residual contribution associated with the transverse phase-space degrees of freedom~\cite{zqgw-wt6x}. The present work follows directly from this development by investigating the Wigner distributions obtained from the small-$x$ expression relating the gluon Wigner distribution to the impact-parameter-dependent dipole scattering amplitude.

In this aim, we employ the relation between the gluon Wigner distribution and the dipole scattering amplitude, using analytical and numerical dipole amplitudes established in the literature~\cite{PhysRevD.59.014017, BARONE1994161, albacete2005nuclear}, and by the solutions of impact-parameter Balitsky-Kovchegov equation \cite{Golec-Biernat:2003naj,Ikeda:2004zp, PhysRevD.99.051502, Bendova:2019psy, Cepila:2024qge}. In addition, we consider cases in which the resulting distributions can be extended from proton to nuclear targets through the geometric scaling properties~\cite{PhysRevLett.94.022002}. This provides a framework for investigating how the transverse phase-space structure described by the Wigner distribution is modified when moving from proton to nuclear systems \cite{Pasechnik:2023mdd}.

The paper is organized as follows. In Sec.~\ref{sec:theoretical_formalism}, we present the theoretical framework, introducing the gluon Wigner distribution in QCD in Sec.~\ref{sec:wigner_distribution_qcd}, the dipole scattering amplitudes employed in this work in Sec.~\ref{sec:dipole_scattering_amplitudes}, and the extension of the results to nuclear targets in Sec.~\ref{sec:approximate_nuclear_extension}. In Sec.~\ref{sec:results}, we present and discuss the resulting Wigner distributions. Finally, Sec.~\ref{sec:conclusion} summarizes our main results and presents our conclusions.

\section{THEORETICAL FORMALISM}
\label{sec:theoretical_formalism}

\subsection{Wigner Distribution in QCD}
\label{sec:wigner_distribution_qcd}

The Wigner distribution was originally introduced as a quantum-mechanical representation of the phase space of a system~\cite{PhysRev.40.749}. Unlike a classical probability distribution, it is a quasi-probability distribution and may therefore assume negative values as a consequence of quantum interference. For a quantum state described by a density matrix $\hat{\rho}$, the Wigner distribution is defined as:
\begin{equation}
W(q,p) = \int_{-\infty}^{\infty}
\frac{dy}{2\pi\hbar}\, e^{-ipy/\hbar} \left\langle
q+\frac{y}{2} \right| \hat{\rho} \left| q-\frac{y}{2} \right\rangle .
\label{eq:wigner_quantum}
\end{equation}
Its marginal distributions reproduce the corresponding position- and momentum-space probability distributions,
\begin{equation}
\int dp\,W(q,p)=|\psi(q)|^2,
\quad
\int dq\,W(q,p)=|\widetilde{\psi}(p)|^2,
\label{eq:wigner_marginals_qm}
\end{equation}
where $\psi(q)$ and $\widetilde{\psi}(p)$ denote the wave functions in coordinate and momentum space, respectively. Thus, the Wigner distribution provides a simultaneous phase-space description while retaining information on the quantum correlations between conjugate degrees of freedom~\cite{PhysRev.40.749,HAGIWARA2015158}.

In QCD, the Wigner distribution provides a phase-space description of the partonic structure of a hadron. It is commonly referred to as a mother distribution because appropriate integrations over the transverse variables yield lower-dimensional partonic distributions~\cite{HAGIWARA2015158,PhysRevD.94.094036}. In particular,
\begin{equation}
\begin{aligned}
\int d^2b\,W(x,k,b) &= T(x,k),\\
\int d^2k\,W(x,k,b) &= G(x,b),
\end{aligned}
\label{eq:wigner_marginals_qcd}
\end{equation}
where $T(x,k)$ and $G(x,b)$ denote the TMD and the impact-parameter-space representation of the GPD at zero skewness, respectively. Integration over both transverse variables gives the corresponding collinear parton distribution function (PDF),
\begin{equation}
\int d^2b\,d^2k\,W(x,k,b)=f(x).
\label{eq:wigner_pdf}
\end{equation}

Equivalently, the Wigner distribution is obtained from the generalized transverse momentum dependent distribution (GTMD) at zero skewness through a Fourier transform with respect to the transverse momentum transfer~\cite{lorce2011quark}. The Wigner distribution therefore provides a common phase-space framework connecting TMDs, GPDs, GTMDs, and PDFs~\cite{HAGIWARA2015158,PhysRevD.94.094036}.

The formal definition of the gluon Wigner distribution in QCD is constructed from a bilocal gluon correlator. For an unpolarized gluon in an unpolarized hadron, the distribution in light cone coordinates is defined as~\cite{HAGIWARA2015158,Hatta:2016:Wigner:Dijet}:
\begin{widetext}
\begin{equation}
xW_g(x,k,b) = \int \frac{dz^-\,d^2z}{(2\pi)^3P^+} \int \frac{d^2\Delta}{(2\pi)^2}\,
e^{-ixP^+z^- -ik\cdot z} e^{-i\Delta\cdot b}
\left\langle P+\frac{\Delta}{2} \right| F^{+i}\!\left(b+\frac{z}{2}\right)
\,\mathcal{U}\, F^{+i}\!\left(b-\frac{z}{2}\right) \,\mathcal{U}^{\dagger}
\left| P-\frac{\Delta}{2} \right\rangle,
\label{eq:gluon_wigner_formal}
\end{equation}
\end{widetext}
where $F^{+i}$ denotes the gluon field-strength tensor, $P^+$ is the plus component of the hadron four-momentum, and $\mathcal{U}$ represents the appropriate gauge-link structure connecting the two field-strength operators to ensure gauge invariance.

The transverse momentum $k$ is Fourier conjugate to the transverse separation $z$, whereas the impact parameter $b$ is Fourier conjugate to the transverse momentum transfer $\Delta$. Thus, the Wigner distribution retains simultaneous information on the longitudinal momentum fraction, transverse momentum, and transverse spatial position of an individual gluon~\cite{HAGIWARA2015158,Hatta:2016:Wigner:Dijet}. It is therefore a single-gluon (one-body) distribution, whereas correlations between distinct gluons require higher-point correlators.

At small-$x$, this formal QCD definition admits a particularly useful representation in terms of the color-dipole scattering amplitude. The gluon Wigner distribution in this regime is related to the dipole $S$-matrix and can therefore be accessed through the small-$x$ dipole formalism~\cite{Hatta:2016:Wigner:Dijet}. The resulting expression, employed in the CGC, is~\cite{PhysRevD.94.094036}:
\begin{equation}
\begin{aligned}
xW(x,k,b) ={} -&\frac{2N_c}{\alpha_s} \int\frac{d^2r}{(2\pi)^2}\,
e^{ik\cdot r} \\ 
&\times \left( \frac{1}{4}\nabla_b^2+k^2 \right) N(r,b,x).
\end{aligned}
\label{eq:wigner_dipole}
\end{equation}
where $N(r,b,x)=1-S(r,b,x)$ is the dipole scattering amplitude, $r$ denotes the transverse dipole size, $N_c=3$ is the number of colors, and $\alpha_s=0.2$ is the strong coupling constant.

Eq.~(\ref{eq:wigner_dipole}) provides the central relation used in the present work, since it allows the gluon Wigner distribution to be evaluated directly from impact-parameter-dependent dipole amplitudes. Instead of solving the complete QCD operator definition, we therefore employ analytical phenomenological parametrizations (toy models) of the dipole amplitude and evaluate their corresponding Wigner distributions within the small-$x$ CGC framework~\cite{Hatta:2016:Wigner:Dijet,PhysRevD.94.094036}.

For the dipole amplitudes considered here, we assume azimuthal symmetry in the transverse plane, {\it i.e.}, $N=N(|r|,|b|,x)$. Under this assumption, the two-dimensional Fourier transform can then be expressed in terms of the zeroth-order Hankel transform, denoted by $\mathcal{H}_0$, and Eq.~(\ref{eq:wigner_dipole}) consequently becomes:
\begin{equation}
xW(x,k,b) = -\frac{2N_c}{\alpha_s} \mathcal{H}_0 \left\{
\left[ \frac{1}{4}\nabla_b^2+k^2 \right] N(r,b,x)
\right\}.
\label{eq:wigner_hankel}
\end{equation}
This symmetry approximation corresponds to obtaining the angle-averaged contribution, $W_0 = \frac{1}{2\pi}\int_0^{2\pi}d\phi_{kb}W(x,\vec{k},\vec{b})$. In the general case, the gluon Wigner distribution may contain nontrivial angular correlations between $k$ and $b$, including the elliptic component discussed in small-$x$ \cite{Pasechnik:2023mdd}. Although this approximation neglects nontrivial azimuthal correlations between $k$ and $b$, it retains the angle-independent component of the Wigner distribution and allows a broad range of nontrivial results to be obtained.

\subsection{Analytical Dipole Scattering Amplitudes}
\label{sec:dipole_scattering_amplitudes}

In the present work, we consider three toy models for the b-dependent dipole amplitude, namely a GBW-like parametrization \cite{PhysRevD.59.014017}, the IP-MV model \cite{PhysRevD.103.094026}, and a model based on the $K$-matrix unitarization prescription \cite{BARONE1994161}. 

The GBW model provides one of the simplest phenomenological descriptions of saturation in the CGC picture~\cite{PhysRevD.59.014017}. Here, we employ a GBW-like parametrization with an impact-parameter-dependent saturation scale (local saturation scale). The dipole amplitude is parametrized as
\begin{equation}
N_{\mathrm{GBW}}(r,b,x) = 1- \exp\left[
-\frac{r^2Q_s^2(x,b)}{4} \right],
\label{eq:GBW_dipole_amplitude}
\end{equation}
where $r$ denotes the transverse size of the color dipole and $Q_s(x,b)$ is the impact-parameter-dependent saturation scale. This sort of “local” geometric scaling, predicted
by the saturation models for deep inelastic scattering, is compatible with the HERA data \cite{Munier:2003bf}. Theoretically, local scaling above the saturation scale can be obtained from linear evolution (BFKL), where $Q^2_{s}(y, b) =\frac{1}{256\Lambda^2b^4} \exp (\lambda y)$ with $y=\ln (1/x)$ \cite{Munier:2003bf,Hatta:2007fg}. Taking into account the non-perturbative profile of the nucleon
introduced as an initial condition on a profile function $S(b) = \frac{1m_{\pi}^2}{\pi}e^{-2m_{\pi}b}$, this leads to a scaling form, with a local saturation scale given by $Q^2_{s}(y, b) =  e^{-2m_{\pi}b/\lambda}\Lambda^2 \exp (\lambda y)$ \cite{Ferreiro:2002kv}.

Here, for the toy model defining $N$, we consider the local saturation scale given by the b-CGC parametrization of the dipole amplitude~\cite{PhysRevD.88.074016}:
\begin{equation}
Q_s(x,b) = \left(\frac{x_0}{x}\right)^{\lambda/2} \exp\left(
-\frac{b^2}{4\gamma_s B_{\mathrm{CGC}}} \right)\text{GeV},
\label{eq:bCGC_saturation_scale}
\end{equation}
where $B_{\mathrm{CGC}}$, $\gamma_s$, $x_0$, and $\lambda$ are parameters obtained from fits to the combined HERA data \cite{Golec-Biernat:2017lfv} . In the present work, we are setting $B_{\mathrm{CGC}}=5.5~\mathrm{GeV}^{-2}$, $\gamma_s=0.6599$, $x_0=0.00105$, and $\lambda=0.2063$~\cite{PhysRevD.88.074016}.

The GBW-like model incorporates color transparency at small dipole sizes, corresponding to weak dipole-target interactions with $N_{\mathrm{GBW}}\propto r^2$, while the amplitude approaches the black-disk limit, corresponding to complete absorption with $N_{\mathrm{GBW}}\rightarrow 1$, for sufficiently large dipoles. Despite its simplicity, the GBW-like parametrization does not explicitly incorporate the full nonlinear evolution of the dipole amplitude. It does not reproduce the power-law behavior expected in the dilute regime.

A more realistic description of the dipole amplitude emerges in the impact-parameter McLerran-Venugopalan (IP-MV) model~\cite{Iancu:2017fzn}.  In the original formulation of the MV
model, there is no explicit impact-parameter dependence. To describe collectivity in small systems, Iancu and Rezaeian introduced inhomogeneity of the target in the transverse plane and proposed a generalization which includes a physically motivated impact-parameter dependence. The approach introduces a dipole orientation relative to the impact parameter, where $\vec{r}\cdot \vec{b} = rb\cos (\theta) $. The Born two-gluon exchange amplitude takes the form $N_{2g}(b,r,\theta) = N_0(b,r) + N_{\theta}(b,r)\cos(2\theta)$. In the simplest case of a homogeneous target,
\begin{eqnarray}
 N_0(b,r) \approx \frac{Q_s^2(b)r^2}{4}\ln \left(  \frac{1}{m^2r^2}+e\right),
\end{eqnarray}
 where the effective gluon mass $m$ plays the role of an infrared cutoff. The local saturation scale is defined as $Q_s^2(b) =Q^2_{s0}e^{-b^2/4R^2}$~\cite{Iancu:2017fzn}.

Following this formulation, in our second toy model, a logarithmic correction to the exponent of the dipole amplitude is included, yielding
\begin{equation}
N_{\mathrm{MV}}(r,b,x) = 1-e^{- r^2Q_s^2(x,b)
\ln\left( \frac{1}{r^2\Lambda_{\mathrm{QCD}}^2}+e \right)/4}.
\label{eq:MV_dipole_amplitude}
\end{equation}
Here, $\Lambda_{\mathrm{QCD}}$ denotes the characteristic infrared scale of QCD. Compared with the GBW-like parametrization, the logarithmic factor introduces a nontrivial modification of the dipole-size dependence and provides a more detailed description of the short-distance behavior. The amplitude still exhibits color transparency for small dipole sizes and approaches the black-disk limit for sufficiently large dipoles.

The third phenomenological description considered here is a color dipole amplitude obtained from the $K$-matrix unitarization procedure~\cite{BARONE1994161}. This toy model allows us to evaluate the theoretical uncertainty using different unitarization schemes.  In the impact-parameter representation, $\Gamma_0(b)$ denotes the bare profile function, or partial-wave amplitude, before unitarization, while $\Gamma(b)$ denotes the corresponding unitarized profile. The $K$-matrix prescription relates these quantities according to
\begin{equation}
\Gamma(b) = \frac{\Gamma_0(b)} {1+\Gamma_0(b)}.
\label{eq:K_matrix_unitarization}
\end{equation}
In contrast to the eikonal prescription, this form provides a rational unitarization of the bare amplitude and approaches the black-disk limit $\Gamma\rightarrow1$ as $\Gamma_0$ becomes large~\cite{BARONE1994161}. In the phenomenological form adopted here, the bare dipole profile is chosen as $\Gamma_0(r,b,x) = \frac{r^2Q_s^2(x,b)}{4}$, leading to the following $K$-matrix dipole amplitude:
\begin{equation}
N_{\mathrm{K}}(r,b,x) =
\frac{r^2Q_s^2(x,b)}
{4+r^2Q_s^2(x,b)}.
\label{eq:K_matrix_dipole_amplitude}
\end{equation}
This expression preserves color transparency and, with the chosen normalization, reproduces the leading small-dipole behavior of the GBW-like parametrization, $N_{\mathrm{K}}\simeq r^2Q_s^2(x,b)/4$ for $rQ_s\ll1$, while ensuring the saturation limit $N_{\mathrm{K}}\rightarrow1$ for $rQ_s\gg1$.

\subsection{Impact Parameter Dependent BK Amplitude}
\label{sec:ci_bk_dipole_amplitude}
Beyond the analytical models for the dipole amplitudes, in this work we are also exploring the dipole amplitudes from the numerical solutions of the impact-parameter-dependent Balitsky-Kovchegov (bBK) evolution following Refs. \cite{PhysRevD.99.051502, PhysRevD.99.051502}. These particular works have solved the bBK evolution using a collinearly improved kernel \cite{Motyka:2009gi,Iancu:2015vea, Iancu:2015joa} in order to suppress the Coulomb tail from the dipole amplitudes. The results have shown, beyond the Coulomb tail suppression, a good agreement between the structure function data from HERA \cite{H1:2009pze} and the solutions of the bBK. In addition, also good agreement for the cross section in the t-channel for the exclusive photoproduction of $J/\psi$ vector mesons off protons and the H1 Collaboration data \cite{H1:2005dtp,H1:2013okq}. 

For the initial condition, we are using a combination of the GBW model \cite{PhysRevD.59.014017}, as already used in this paper, in order to describe the dipole size $r$ and a thickness function to capture the impact parameter dependence. The initial condition is given by
\begin{equation}
    N(r, b, Y=0)= 1 - \exp\left[ - \frac{1}{2} \frac{Q_s^{2}}{4} r^2 T(b_{q_1}, b_{q_2}) \right].
    \label{eq:cibBK_IC}
\end{equation}
Here we define $b_{q_i}$ as the impact parameters of the quark-antiquark that compose the given dipole. The thickness function is defined with a Gaussian profile as
\begin{equation}
    T(b_{q_1}, b_{q_2})  = \exp \left(-\frac{b^{2}_{q_1}}{2 B} \right) + \exp \left(-\frac{b^{2}_{q_2}}{2 B} \right).
\end{equation}
The parameters $B = 3.22~\text{GeV}^{-2}$ and $Q_s^{2}= 0.49 ~\text{GeV}^{2}$ were adjusted by the authors in Ref. \cite{PhysRevD.99.051502} (for more details about the numerical implementation of the bBK evolution, refer to the same work \cite{PhysRevD.99.051502}). In addition, for the numerical solutions of this paper, we have set the evolution to run until Y = 12, as well as the grids in $\log_{10}(r)$ and $\log_{10}(b)$ covering the range $10^{-5}$ to $10^{5}$ GeV$^{-1}$.

\subsection{Approximate Nuclear Extension of the GBW-like Model}
\label{sec:approximate_nuclear_extension}

Even at an approximate level, the results obtained in this work can be extended to nuclear targets in \(pA\) collisions. To this end, we adopt a Gaussian nuclear profile~\cite{gotsman2000shadowing},
\begin{equation}
S_A(b)=\frac{A}{\pi R_A^2}
\exp\left(-\frac{b^2}{R_A^2}\right),
\end{equation}
where \(R_A\) is the width parameter of the Gaussian profile, defined as \(R_A^2=17.361~\mathrm{GeV}^{-2}A^{2/3}\), rather than the conventional nuclear radius. The profile is normalized such that \(\int d^2b\,S_A(b)=A\).

Following the first-scattering approximation for the dipole-nucleus cross section~\cite{armesto2002simple}, the nuclear saturation scale is given by
\begin{align}
Q_{s,A}^2(x,b)
&=
\frac{1}{2}A T_A(b)\sigma_0^{\mathrm{GBW-like}}
Q_{s,p,0}^2(x)
\nonumber\\
&=\frac{1}{2}\sigma_0^{\mathrm{GBW-like}}
S_A(b)Q_{s,p,0}^2(x),
\label{eq:nuclear_saturation_scale}
\end{align}
where $S_A(b)=A T_A(b)$ and $Q_{s,p,0}^2(x)\equiv Q_s^2(x,b=0)$ denotes the impact-parameter-independent part of the proton saturation scale.

The normalization $\sigma_0^{\mathrm{GBW-like}}$ is determined from the impact-parameter-integrated GBW-like dipole amplitude. Using the proton saturation scale of Eq.~\ref{eq:bCGC_saturation_scale}, its squared form can be written as
\begin{equation}
Q_s^2(x,b)=Q_{s,p,0}^2(x)
\exp\left(-\frac{b^2}{B_p}\right),
\end{equation}
with $B_p=2\gamma_s B_{\mathrm{CGC}}$. Defining $\nu=r^2Q_{s,p,0}^2(x)/4$, the dipole-proton cross section becomes
\begin{align}
\sigma_{dp}(x,r)
&=2\int d^2b\,N_{\mathrm{GBW-like}}(r,b,x)
\nonumber\\
&=2\pi B_p
\left[\gamma_E+\ln\nu+\Gamma(0,\nu)\right],
\end{align}
where $\Gamma(0,\nu)$ is the incomplete gamma function. In the color-transparency limit, $\nu\ll1$, the leading contribution is $\sigma_{dp}(x,r)\simeq 2\pi B_p\nu$.

Comparing with the small-dipole limit of the conventional GBW cross section, $\sigma_{dp}\simeq\sigma_0\nu$, one obtains $\sigma_0^{\mathrm{GBW-like}}=4\pi\gamma_s B_{\mathrm{CGC}}$. This normalization is consistent with the Gaussian eikonal formulation~\cite{Ben:2017xny}.

Substituting the Gaussian nuclear profile and the normalization into Eq.~(\ref{eq:nuclear_saturation_scale}), we obtain
\begin{equation}
Q_{s,A}^2(x,b)=
\frac{2A\gamma_s B_{\mathrm{CGC}}}{R_A^2}
Q_{s,p,0}^2(x)
\exp\left(-\frac{b^2}{R_A^2}\right).
\end{equation}
It should be noted that the nuclear saturation scale in Eq.~(\ref{eq:nuclear_saturation_scale}) relies on the first-scattering approximation. In the original nuclear analysis, this approximation alone did not provide a satisfactory description of the structure-function data, indicating that higher-order rescattering effects and preasymptotic contributions may be relevant~\cite{armesto2002simple}. Therefore, the present construction should be regarded as a phenomenological estimate rather than a complete description of nuclear saturation dynamics.

\section{Results and Discussions}
\label{sec:results}

In this section, we present and discuss the results obtained from the impact-parameter-dependent dipole amplitudes considered in this work. We first consider the GBW-like model, for which the analytical expression obtained from Eq.~\ref{eq:wigner_hankel} can be written in terms of the geometric scaling variable $\tau=k^2/Q_s^2$ as

\begin{widetext}
\begin{equation}
xW_{\mathrm{GBW}}(x,k,b) = \frac{N_c e^{-\tau}}
{\pi\alpha_s Q_s^2(x,b)} \left\{
4\alpha +8\alpha^2b^2 -\left[
4\alpha +24\alpha^2b^2 -2Q_s^2(x,b) \right]\tau +8\alpha^2b^2\tau^2 \right\},
\label{eq:wigner_gbw_analytical}
\end{equation}
\end{widetext}
where $\alpha=1/(4\gamma_s B_{\mathrm{CGC}})$. The analytical derivation of Eq.~\ref{eq:wigner_gbw_analytical}, starting from the GBW dipole amplitude of Eq.~\ref{eq:GBW_dipole_amplitude}, is presented in Appendix~\ref{app:gbw_derivation}.

Next, we consider the $K$-matrix unitarization prescription. The corresponding analytical expression for the gluon Wigner distribution is
\begin{widetext}
\begin{equation}
xW_{\mathrm K}(x,k,b)
=
\frac{4N_c}{\pi\alpha_s Q_s^2(x,b)}
\Bigg\{
\left[
Q_s^2(x,b)\tau
+2\alpha
+4\alpha^2b^2
+4\alpha^2b^2\tau
\right]K_0(2\sqrt{\tau})
-
2\alpha\sqrt{\tau}
\left(1+4\alpha b^2\right)
K_1(2\sqrt{\tau})
\Bigg\},
\label{eq:wigner_kmatrix_analytical}
\end{equation}
\end{widetext}
where $K_0$ and $K_1$ denote the modified Bessel functions of the second kind of orders zero and one, respectively. The analytical derivation of Eq.~\ref{eq:wigner_kmatrix_analytical}, starting from the $K$-matrix dipole amplitude of Eq.~\ref{eq:K_matrix_dipole_amplitude}, is presented in Appendix~\ref{app:kmatrix_derivation}.

\begin{figure*}[t]
    \centering
    \begin{tabular}{ccc}
    \includegraphics[width=0.5\textwidth]{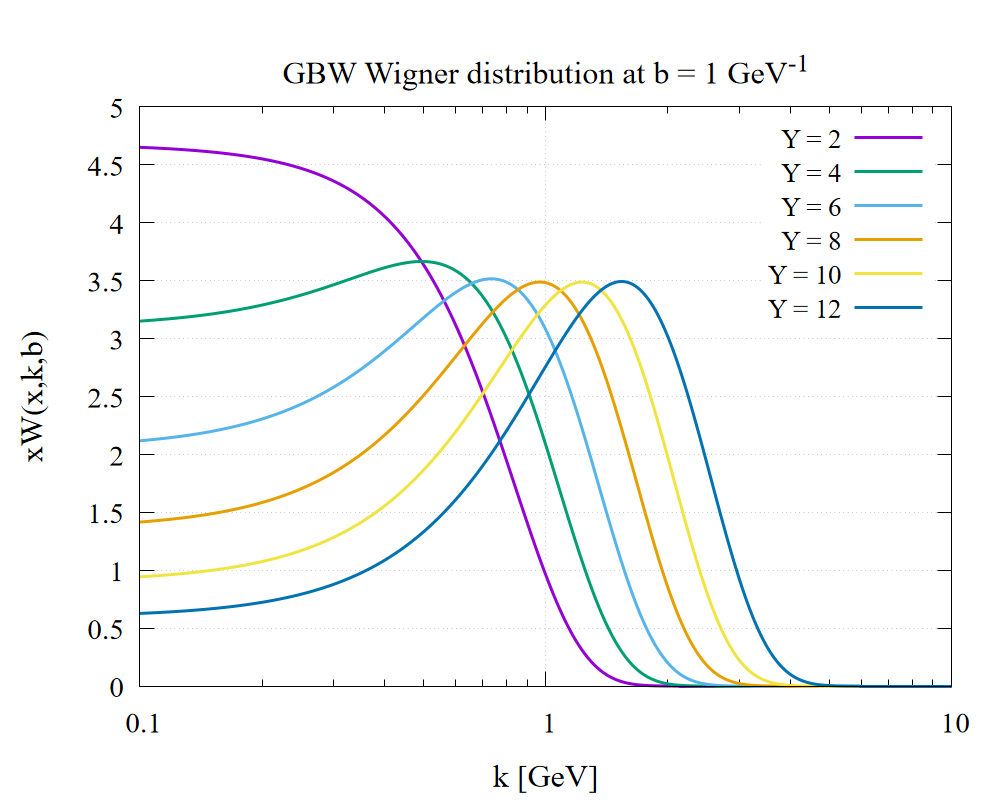} &
    \includegraphics[width=0.5\textwidth]{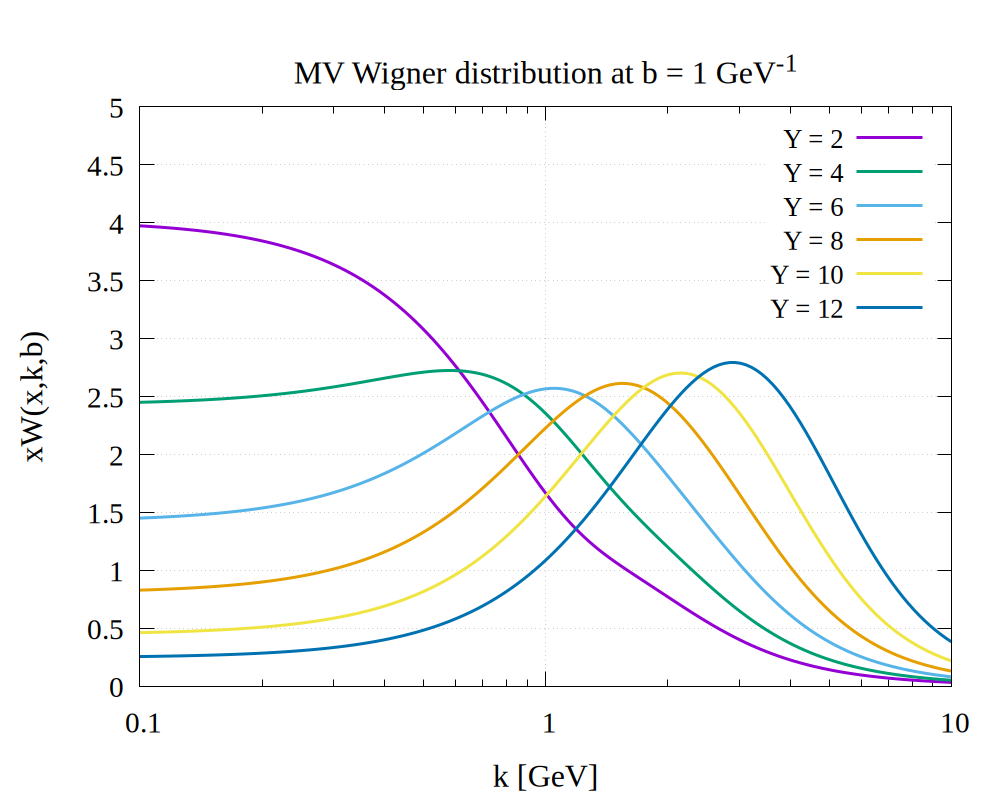} \\
    \includegraphics[width=0.5\textwidth]{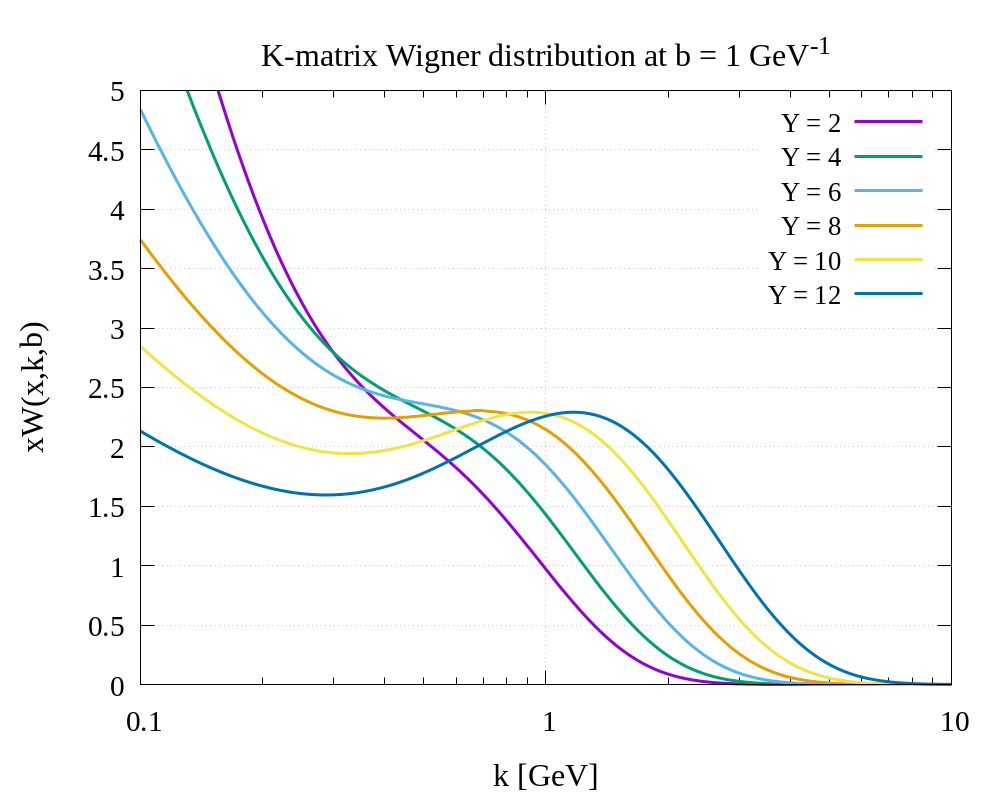} &
    \includegraphics[width=0.5\textwidth]{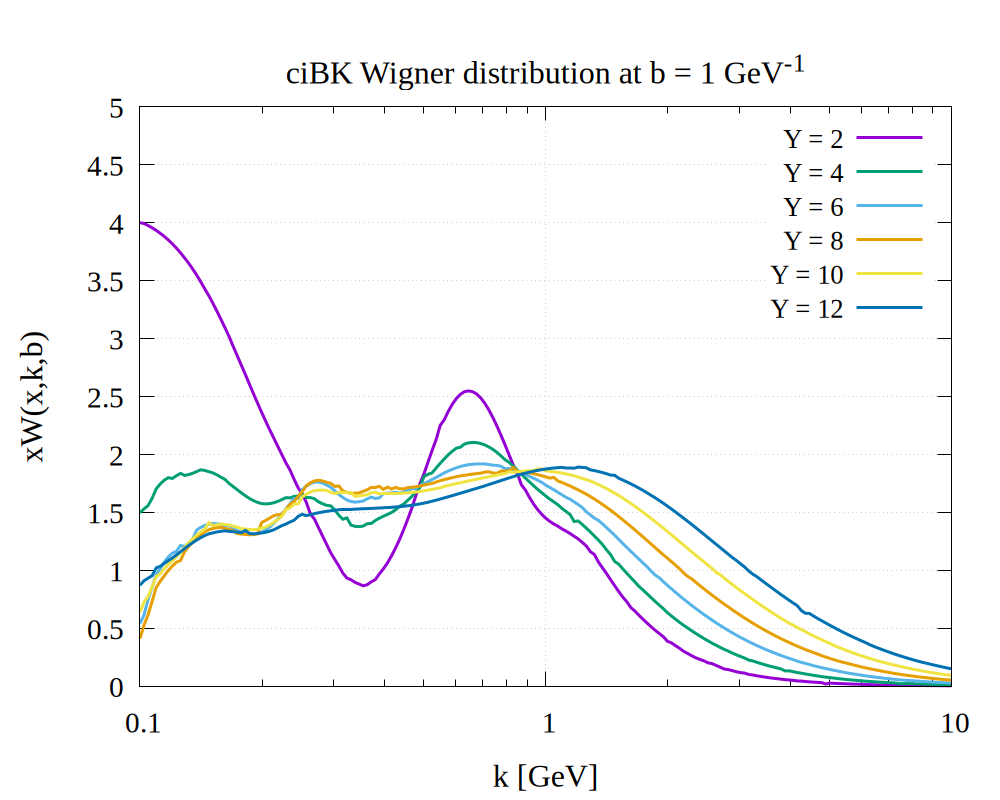} 
    \end{tabular}
    \caption{Gluon Wigner distribution $xW(x, b, k, Y)$ as a function of the transverse momentum $k$ for $b = 1\,\mathrm{GeV}^{-1}$ for (top left panel) GBW, (top right panel) MV, (bottom left panel) K-matrix, and (bottom right panel) ciBK models considering rapidities $Y=2,4,6,8,10,12$.}
\label{fig:wigner_gbw_1D}
\end{figure*}

\begin{figure*}[t]
    \centering
    \begin{tabular}{ccc}
    \includegraphics[width=0.5\textwidth]{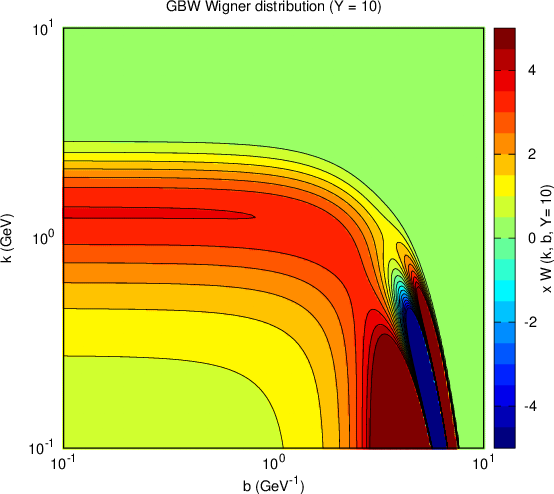} &
    \includegraphics[width=0.5\textwidth]{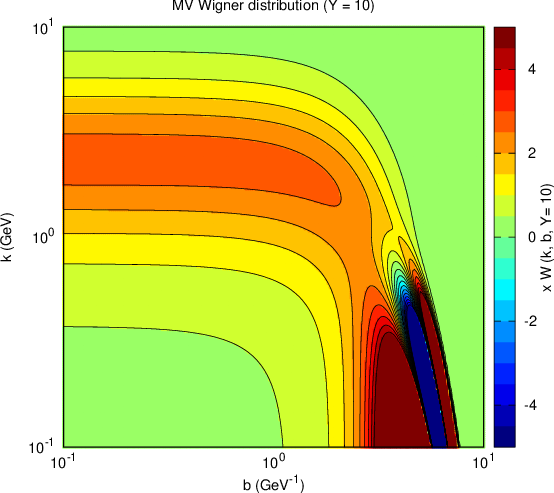} \\
    \includegraphics[width=0.5\textwidth]{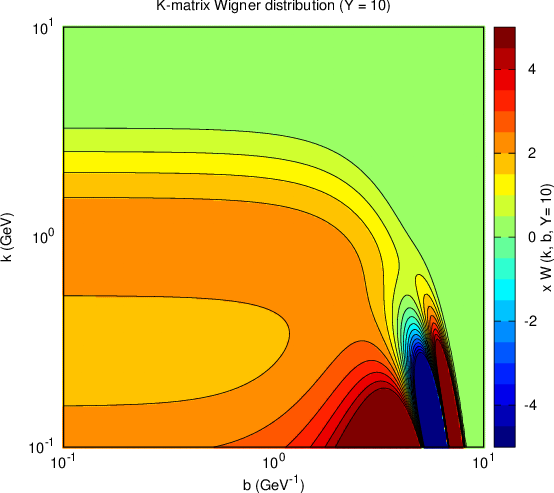} &
    \includegraphics[width=0.5\textwidth]{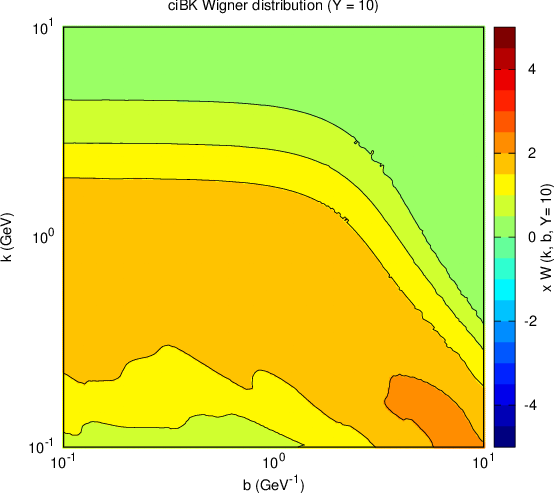} 
    \end{tabular}
    \caption{Gluon Wigner distribution $xW(x, b, k, Y)$ as a function of the transverse momentum $k$ and impact parameter $b$ with Y = 10 for (top left panel) GBW, (top right panel) MV, (bottom left panel) K-matrix, and (bottom right panel) ciBK models.}
    \label{fig:gbw3d}
\end{figure*}

\begin{figure*}[t]
\centering
    \includegraphics[width=0.7\textwidth]{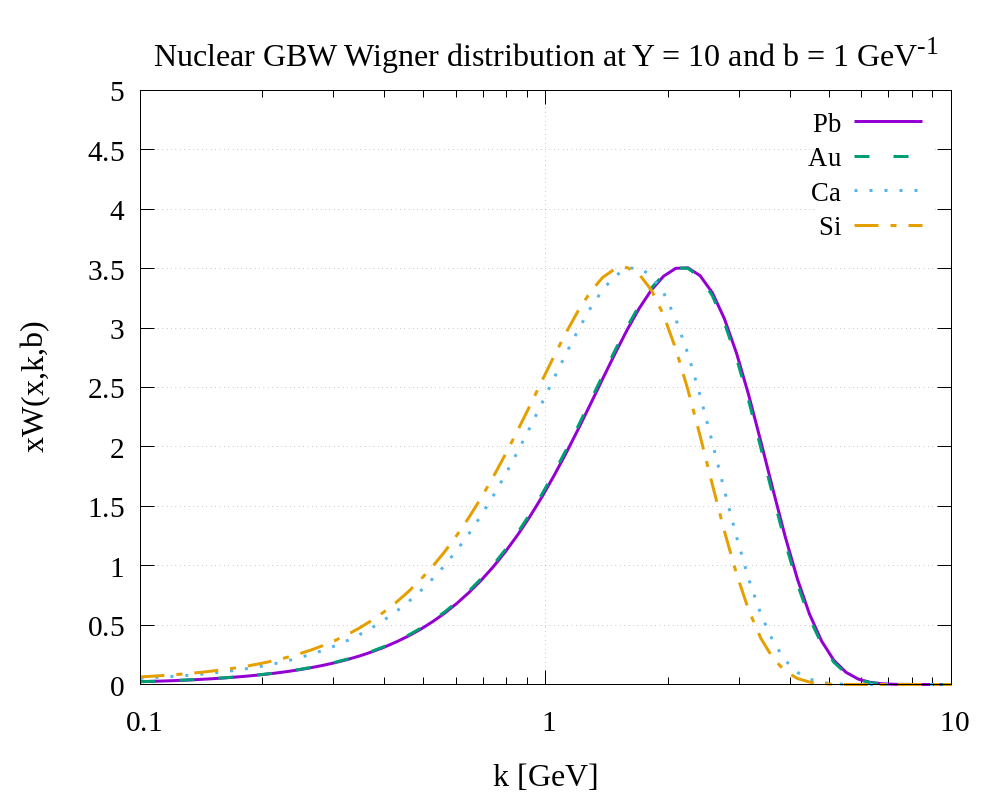}
\caption{Nuclear GBW-like gluon Wigner distribution at $Y=10$ and $b=1~\mathrm{GeV}^{-1}$ for $^{208}$Pb, $^{197}$Au, $^{40}$Ca, and $^{28}$Si. The different line styles distinguish the nuclear targets.}
\label{fig:wigner_gbw_nuclear}
\end{figure*}

In  Fig.~\ref{fig:wigner_gbw_1D} we present our results for the gluon Wigner distribution as a function of $k$ for $b = 1\,\mathrm{GeV}^{-1}$, considering different values of $Y$. In particular, in the top-left and bottom-left panels we present our results for GBW and K-matrix models from Eqs. (\ref{eq:wigner_gbw_analytical}) and (\ref{eq:wigner_kmatrix_analytical}), respectively. On the other hand, the top-right and bottom-right panels present our numerical results for the gluon Wigner distribution considering IP-MV and ciBK dipole amplitudes, respectively. In contrast to the GBW and K-matrix cases, the logarithmic dependence of IP-MV on the dipole size prevents the Hankel transform from being reduced to a simple closed analytical expression. Therefore, the corresponding Wigner distribution is evaluated numerically. To evaluate the Hankel transform of Eq. (\ref{eq:wigner_hankel}) numerically with high accuracy, we divide the integral into $5\times 10^{4}$ subintegrals, each corresponding to an interval between consecutive zeros of the Bessel function, and sum their contributions using the Euler–van Wijngaarden algorithm \cite{Press:1992zz} to accelerate convergence.

As shown in the top-left panel of Fig.~\ref{fig:wigner_gbw_1D}, the position of the maximum of the GBW-like Wigner distribution shifts progressively toward larger transverse momenta as the rapidity increases. For $Y=2$, the maximum remains at the lower boundary of the interval considered, $k=0.1~\mathrm{GeV}$, whereas for $Y=4$, $6$, $8$, $10$, and $12$ it occurs at $k_{\mathrm{peak}}\simeq0.494$, $0.734$, $0.968$, $1.231$, and $1.536~\mathrm{GeV}$, respectively. This displacement follows the growth of the saturation scale with $Y$ and, for $Y\geq6$, the peak position becomes increasingly close to the saturation scale, with $k_{\mathrm{peak}}/Q_s\simeq0.86$-$0.97$. At the same time, the maximum value of the distribution remains nearly constant for $Y\gtrsim6$, varying only from $xW_{\max}\simeq3.52$ at $Y=6$ to $xW_{\max}\simeq3.49$ at $Y=12$.

The behavior at low rapidity, particularly at $Y=2$, deserves some caution. At this value, corresponding to $x=e^{-2}\simeq0.135$, the peak remains at the lower boundary of the momentum range considered, in contrast with the systematic shift observed at larger $Y$. This occurs outside the region where the small-$x$ approximation underlying the relation between the gluon Wigner distribution and the dipole amplitude is expected to be most reliable. In this kinematic region, quark contributions become increasingly relevant at moderate and large $x$, where the small-$x$ approximation breaks down~\cite{Hatta:2016:Wigner:Dijet}. Moreover, the original GBW model was constructed and fitted to DIS data in the region $x<0.01$~\cite{PhysRevD.59.014017}. The Wigner distribution is also sensitive to the large-$r$ behavior of the dipole amplitude and to its infrared regularization, with the resulting peak position depending on the prescription adopted~\cite{PhysRevD.94.094036}.

We next consider the MV-like dipole amplitude.  As shown in the top right panel of Fig.~\ref{fig:wigner_gbw_1D}, the position of the maximum shifts progressively toward larger transverse momenta as the rapidity increases, but faster than in the GBW-like case. For $Y=2$, the maximum remains at the lower boundary of the interval considered, $k=0.1~\mathrm{GeV}$, whereas for $Y=4$, $6$, $8$, $10$, and $12$ it occurs at $k_{\mathrm{peak}}\simeq0.565$, $1.063$, $1.537$, $2.154$, and $2.929~\mathrm{GeV}$, respectively. This shift follows the growth of the saturation scale, with $k_{\mathrm{peak}}$ remaining of the same order as $Q_s$ as $Y$ increases. The maximum value also approaches a nearly constant value, increasing from $xW_{\max}\simeq2.72$ at $Y=4$ to $xW_{\max}\simeq2.79$ at $Y=12$. In general, results from GBW and IP-MV Wigner distributions are similar, with the normalization of the distributions being larger for small $k$, while IP-MV has a longer tail for large $k$.

As shown in the bottom-left panel of Fig.~\ref{fig:wigner_gbw_1D}, the K-matrix Wigner distribution exhibits a pronounced infrared enhancement. Within the considered interval, \(0.1\leq k\leq10~\mathrm{GeV}\), the largest values for \(Y=2,4,6,8,\) and \(10\) occur at the lower boundary, \(k=0.1~\mathrm{GeV}\), with \(xW_{\mathrm K}\simeq7.535\), \(6.120\), \(4.839\), \(3.744\), and \(2.846\), respectively. For \(Y=8\) and \(10\), a secondary maximum develops at finite transverse momentum, located at \(k\simeq0.682\) and \(0.916~\mathrm{GeV}\), respectively, with a nearly constant magnitude \(xW_{\mathrm K}\simeq2.29\). At \(Y=12\), this finite-momentum maximum becomes the largest value within the plotted interval, occurring at \(k_{\mathrm{peak}}\simeq1.164~\mathrm{GeV}\), with \(xW_{\max}\simeq2.292\), whereas the value at the lower boundary decreases to \(xW_{\mathrm K}\simeq2.132\).

The pronounced enhancement at small transverse momentum is related to the large-dipole behavior of the K-matrix amplitude. In particular, its algebraic approach to the saturation limit, \(1-N_{\mathrm K}\propto1/(r^2Q_s^2)\), generates a logarithmic infrared contribution through the Fourier-Bessel transform. This behavior is therefore associated with the long-distance sensitivity of the adopted parametrization, rather than with numerical instabilities. At fixed small \(k\), the enhancement is more pronounced at lower rapidities, where the saturation scale is smaller. A related infrared regularization mechanism was considered in~\cite{BARONE1994161}, which introduced an effective gluon mass associated with the confinement radius to ensure the infrared finiteness of the dipole cross section.

Finally, in the bottom right panel of Fig. \ref{fig:wigner_gbw_1D}, we show the solutions for the bBK evolution with the collinearly improved kernel, for the initial condition in Eq. \ref{eq:cibBK_IC}. For $Y = 2$, the Wigner distribution appears smooth and exhibits a change in concavity, a feature not observed in the other solutions. Furthermore, we observe a behavior consistent with many previously presented solutions, where the Wigner distributions shift and grow in magnitude, which is an expected result. A significant aspect of these solutions is that the tails of the dipole amplitude-though suppressed-become more pronounced as $Y$ increases. This causes the curves to lose their smoothness and the distinct change in concavity (seen at $Y = 2$) to become less apparent. Overall, as with the other solutions, the Wigner distribution decreases at low momentum values and approaches zero for large values of $k$.

In Fig. \ref{fig:gbw3d} we present predictions for the corresponding two-dimensional gluon Wigner distributions. We show results for $Y = 10$ as a function of momentum and impact parameter. The top left panel of Fig.~\ref{fig:gbw3d} shows the GBW-like gluon Wigner distribution. The distribution is smooth in the central region, but develops pronounced oscillations and changes sign at small $k$ and large $b$, with the effect becoming stronger as $k$ decreases. This behavior indicates a strong sensitivity to the infrared region of the dipole transform, which becomes increasingly relevant in the proton periphery. Similar infrared sensitivity was found in~\cite{PhysRevD.94.094036}, which introduced a Gaussian damping factor to suppress large-$r$ contributions in the Wigner transform.

The two-dimensional distribution shown in the top right panel of Fig.~\ref{fig:gbw3d} considers the IP-MV gluon Wigner distribution. It exhibits a smoother behavior at moderate and large impact parameters, while, similarly to the GBW-like model, pronounced oscillations and sign changes emerge at small $b$ and larger $k$. The distribution is otherwise concentrated around the momentum scale set by $Q_s(x,b)$ and decreases toward the large-$b$ region.

The two-dimensional distribution shown in the bottom-left panel of Fig.~\ref{fig:gbw3d} corresponds to the K-matrix dipole amplitude. This solution presents a smooth structure over the central impact-parameter region and is progressively suppressed toward larger $b$, while its characteristic momentum scale increases with rapidity. This behavior reflects the saturation of the dipole amplitude induced by the $K$-matrix unitarization~\cite{BARONE1994161}.

In the bottom right plot of Fig. \ref{fig:gbw3d} we present solutions considering the ciBK dipole amplitude. Our results indicate that, unlike other distributions, this one exhibits neither oscillations nor negative values in the region of low momentum and high impact parameter. On the other hand, at small values of $k$, the solution becomes less smooth numerically, caused both by the dipole amplitudes and by the numerical Hankel transform, which accentuates these fluctuations via the Laplacian term.

The approximate nuclear extension of the GBW-like model described in Sec.~\ref{sec:approximate_nuclear_extension} allows the Wigner distribution obtained for proton targets to be extended to nuclear systems. Within this prescription, we replace $Q_s^2(x,b)$ by the nuclear saturation scale $Q_{s,A}^2(x,b)$ and use the corresponding Gaussian-profile parameter $\alpha_A=1/(2R_A^2)$ in the analytical expression for the Wigner distribution. We apply this prescription to the GBW-like Wigner distributions for the nuclei $^{208}$Pb, $^{197}$Au, $^{40}$Ca, and $^{28}$Si, considering $Y=10$ and $b=1~\mathrm{GeV}^{-1}$. The resulting distributions are shown in Fig.~\ref{fig:wigner_gbw_nuclear}.

Using the analytical expression derived in Eq.~\ref{eq:wigner_gbw_analytical}, whose derivation is presented in Appendix~\ref{app:gbw_derivation}, together with the nuclear saturation scale given in Eq.~\ref{eq:nuclear_saturation_scale}, we obtain
\begin{widetext}
\begin{equation}
xW_{\mathrm{GBW}}^{A}(x,k,b)
=
\frac{N_c e^{-\tau_A}}
{\pi\alpha_s Q_{s,A}^2(x,b)}
\left\{
4\alpha_A
+8\alpha_A^2b^2
-\left[
4\alpha_A
+24\alpha_A^2b^2
-2Q_{s,A}^2(x,b)
\right]\tau_A
+8\alpha_A^2b^2\tau_A^2
\right\},
\label{eq:wigner_gbw_nuclear_analytical}
\end{equation}
\end{widetext}

As shown in Fig.~\ref{fig:wigner_gbw_nuclear}, the nuclear enhancement of the saturation scale shifts the maximum of the Wigner distribution toward larger transverse momenta for heavier nuclei. The peak positions are found at $k_{\mathrm{peak}}\simeq2.17$, $2.16$, $1.65$, and $1.55~\mathrm{GeV}$ for Pb, Au, Ca, and Si, respectively, while the corresponding maximum values remain nearly unchanged, with $xW_{\max}\simeq3.51$. The systematic displacement of the peak therefore follows the increase of the nuclear saturation scale, whereas the magnitude of the maximum is comparatively insensitive to the nuclear mass number. After the maximum, the distributions decrease rapidly, with the Pb and Au curves remaining visible up to larger transverse momenta than the lighter nuclei.

\section{SUMMARY AND CONCLUSIONS}
\label{sec:conclusion}
In this work, we investigated gluon Wigner distributions in the small-$x$ regime using analytical dipole parametrizations, namely GBW-like, IP-MV, and $K$-matrix models, as well as numerical solutions of the impact-parameter-dependent Balitsky-Kovchegov equation. We derived closed analytical expressions for the GBW-like and $K$-matrix distributions and compared the different approaches as functions of transverse momentum $k$, rapidity $Y$, and impact parameter $b$. We also examined their two-dimensional phase-space structure, identifying characteristic features such as oscillations and regions of negativity.

Previous studies have numerically evaluated gluon Wigner distributions by solving the impact-parameter-dependent BK equation, including both azimuthally symmetric and elliptic components~\cite{PhysRevD.94.094036}, and investigated their connection to angular correlations in diffractive dijet production~\cite{Hatta:2016:Wigner:Dijet}. To control unphysical contributions from large dipole sizes, an additional Gaussian damping factor, $e^{-\epsilon r^2}$, was introduced in the numerical Wigner transform~\cite{PhysRevD.94.094036}. This procedure differs from the Husimi construction, which involves Gaussian smearing in both impact parameter and transverse momentum~\cite{HAGIWARA2015158}. In contrast, our calculations provide estimates without such an additional regulator. Moreover, the analytical expressions obtained for the GBW-like and $K$-matrix models offer computationally efficient results that can serve as useful benchmarks for future studies. Our analysis focuses on the azimuthally averaged component and does not include the elliptic harmonic.

A further contribution is the approximate nuclear extension of the GBW-like model, through which we estimated the gluon Wigner distributions for $^{28}\mathrm{Si}$, $^{40}\mathrm{Ca}$, $^{197}\mathrm{Au}$, and $^{208}\mathrm{Pb}$ at fixed impact parameter $b=1~\mathrm{GeV}^{-1}$. The peak shifts toward larger transverse momenta for heavier nuclei, while its magnitude remains nearly unchanged. This provides an explicit estimate of the nuclear dependence of the gluon phase-space distribution, complementing previous numerical studies. These results may serve as input for phenomenological estimates of gluon-sensitive observables in future electron-ion colliders, particularly diffractive dijet production in DIS, which provides access to the transverse structure of small-$x$ gluons~\cite{Hatta:2016:Wigner:Dijet}.

We emphasize that the distributions obtained here are single-gluon (one-body) Wigner distributions, describing the transverse phase-space structure of individual gluons, and should therefore be distinguished from multiparton distributions and two-particle correlation functions. Nevertheless, their experimental access does not necessarily require a single-particle final state, as illustrated by diffractive dijet production. Complementary information on the spatial structure and coherence properties of the emitting source can be obtained from Hanbury Brown--Twiss (HBT) correlations~\cite{WIEDEMANN1999145}. Within the CGC framework, such correlations have also been investigated in double-parton scattering, including quantum-statistical effects in photon and quark production~\cite{PhysRevD.95.114028,PhysRevD.96.074018}. Together with event-by-event flow fluctuations~\cite{Mrowczynski:2002bw}, these studies motivate future extensions toward two-gluon Wigner distributions and higher-point partonic correlators. Further developments should also incorporate more realistic nuclear dipole amplitudes and rescattering effects to improve the description of nuclear dynamics and enable quantitative predictions for future collider experiments.

\section*{Acknowledgments}

The authors thank Cédric Lorcé and Marek Ta\v{s}evsk\'y for their comments on the manuscript. The authors thank Marek Matas for providing a version of the bBK solver. G.S.R. acknowledges support from the Conselho Nacional de Desenvolvimento Cient\'{\i}fico e Tecnol\'ogico (CNPq, Brazil), Grant No. 150338/2026-0.
G.R.S. is supported by the CAPES doctoral fellowship 88887.005836/2024-00 and 88881.263438/2026-01. The work of R.F. is supported by FAPERGS. G.T. thanks Bolsa de produtividade CNPQ 305731/2023-8 and FAPESP 2023/06278-2, as well as FAPESP temático 2023/13749-1 for support. M.V.T.M. acknowledges support from CNPq/Brazil grant number 303075/2022-8 and Project CNPq INCT-FNA process 408419/2024-5.

\appendix

\section{Analytical derivations of the Wigner distributions}
\label{app:analytical_derivations}

In this appendix, we provide the analytical derivations of the Wigner distributions obtained from the dipole scattering amplitudes considered in this work. Starting from Eq.~\ref{eq:wigner_hankel}, we explicitly perform the substitution of the corresponding dipole amplitude and derive the intermediate expressions required for the analytical evaluation presented in Sec.~\ref{sec:results}.

\subsection{GBW dipole amplitude}
\label{app:gbw_derivation}

Starting from the GBW dipole amplitude given in Eq.~\ref{eq:GBW_dipole_amplitude}, we define the differential operator acting on the dipole amplitude as
\begin{equation}
\mathcal{D}(r,b,x) \equiv \left[ \frac{1}{4b}
\frac{\partial}{\partial b} \left( b\frac{\partial}{\partial b}
\right) +k^2 \right] N(r,b,x).
\label{eq:app_gbw_operator_definition}
\end{equation}

Using the impact-parameter dependent saturation scale introduced in Eq.~\ref{eq:bCGC_saturation_scale}, and defining $\alpha=1/4\gamma_s B_{\mathrm{CGC}}$, the explicit evaluation of Eq.~(\ref{eq:app_gbw_operator_definition}) gives
\begin{equation}
\begin{aligned}
\mathcal{D}_{\mathrm{GBW}}(r,b,x)
={}& -\frac{\alpha r^2Q_s^2(x,b)}{4} e^{-r^2Q_s^2(x,b)/4}\\ &\times \left[ 2-4\alpha b^2 +\alpha b^2r^2Q_s^2(x,b) \right] \\
&+ k^2 \left[ 1-e^{-r^2Q_s^2(x,b)/4} \right].
\end{aligned}
\label{eq:app_gbw_operator}
\end{equation}

Substitution into Eq.~\ref{eq:wigner_hankel} yields
\begin{equation}
xW_{\mathrm{GBW}}(x,k,b) = -\frac{2N_c}{\alpha_s}
\mathcal{H}_0 \left\{ \mathcal{D}_{\mathrm{GBW}}(r,b,x)
\right\}.
\label{eq:app_gbw_wigner_operator}
\end{equation}

Using the definition of the zeroth-order Hankel transform, the resulting expression can be separated into two contributions,
\begin{equation}
xW_{\mathrm{GBW}}(x,k,b) = -\frac{N_c}{\pi\alpha_s}
\left( I_1+I_2 \right),
\label{eq:app_gbw_I12}
\end{equation}
where
\begin{equation}
\begin{aligned}
I_1 ={}& -\frac{\alpha Q_s^2(x,b)}{4} \int_0^\infty dr\,r^3J_0(kr)
e^{-r^2Q_s^2(x,b)/4} \\
&\times \left[ 2-4\alpha b^2 +\alpha b^2r^2Q_s^2(x,b)
\right],
\end{aligned}
\label{eq:app_gbw_I1}
\end{equation}
and
\begin{equation}
I_2 = k^2 \int_0^\infty dr\,rJ_0(kr) \left[ 1-e^{-r^2Q_s^2(x,b)/4}
\right].
\label{eq:app_gbw_I2}
\end{equation}
Introducing $a=Q_s^2(x,b)/4$, the required Hankel integrals are obtained from
\begin{equation}
A_0(a,k) = \int_0^\infty dr\,rJ_0(kr)e^{-ar^2} = \frac{1}{2a}
e^{-k^2/(4a)},
\label{eq:app_gbw_A0}
\end{equation}
with the higher moments generated by differentiation with respect to $a$,
\begin{equation}
A_1(a,k) = -\frac{\partial A_0}{\partial a},\qquad A_2(a,k)
= \frac{\partial^2 A_0}{\partial a^2}.
\label{eq:app_gbw_A12}
\end{equation}
The remaining contribution from the non-exponential term is treated using the corresponding distributional identity for the zeroth-order Hankel transform. Combining the resulting expressions and introducing the scaling variable $\tau$, one obtains the analytical expression for the GBW Wigner distribution presented in Eq.~\ref {eq:wigner_gbw_analytical}.
\newline

\subsection{K-matrix dipole amplitude}
\label{app:kmatrix_derivation}

The K-matrix dipole amplitude of Eq. (13) can be written as
\begin{equation}
N_{\mathrm K}(r,b,x)
=
1-\frac{1}{1+r^2Q_s^2(x,b)/4}.
\end{equation}

For $k>0$, the transform of the constant term corresponds to a distributional contribution localized at $k=0$ and does not contribute to the regular part of the distribution. The remaining term follows from the standard Hankel integral, giving $G(k,b,x)\equiv\mathcal{H}_0\{N_{\mathrm K}\}=-4K_0(z)/Q_s^2(x,b)$, with $z\equiv2k/Q_s(x,b)$.

Since the operator $\mathcal{D}$ (Eq. A1) acts only through $b$-derivatives and multiplication by $k^2$, both of which commute with the $r$-integration defining $\mathcal{H}_0$, it is convenient to evaluate the Hankel transform first and subsequently apply $\mathcal{D}$ to the resulting function of $(k,b)$. Using the impact-parameter-dependent saturation scale of Eq. 9, the chain rule $\partial Q_s/\partial b=-2\alpha bQ_s$ reduces $\mathcal{D}G$ to derivatives with respect to $Q_s$:
\begin{equation}
\mathcal{D}G
=
\alpha^2b^2Q_s^2
\frac{\partial^2G}{\partial Q_s^2}
-\alpha Q_s(1-\alpha b^2)
\frac{\partial G}{\partial Q_s}
+k^2G,
\end{equation}
with
\begin{equation}
\begin{aligned}
\frac{\partial G}{\partial Q_s}
&=
\frac{4}{Q_s^3}
\left[2K_0(z)-zK_1(z)\right],
\\
\frac{\partial^2G}{\partial Q_s^2}
&=
-\frac{4}{Q_s^4}
\left[(z^2+6)K_0(z)-5zK_1(z)\right].
\end{aligned}
\end{equation}

Substituting these expressions into the previous equation and regrouping the coefficients of $K_0(z)$ and $K_1(z)$ yields
\begin{equation}
\begin{aligned}
\mathcal{D}G
=
-\frac{4}{Q_s^2}
\Big\{&
[k^2+2\alpha+4\alpha^2b^2
+\alpha^2b^2z^2]K_0(z)
\\
&-\alpha z(1+4\alpha b^2)K_1(z)
\Big\}.
\end{aligned}
\end{equation}

Introducing the geometric scaling variable $\tau=k^2/Q_s^2(x,b)$, with $z=2\sqrt{\tau}$, one obtains the analytical expression for the K-matrix Wigner distribution presented in Eq.~\ref{eq:wigner_kmatrix_analytical}.

\bibliographystyle{h-physrev}
\bibliography{ref}

\end{document}